\documentclass[letterpaper,twocolumn,10pt]{article}
\usepackage{setspace}
\usepackage{usenix}

\usepackage{amsmath}

\usepackage[hang,flushmargin]{footmisc}
\usepackage{booktabs} %
\usepackage{subcaption} %
\usepackage[normalem]{ulem}
\usepackage[export]{adjustbox}
\usepackage{enumitem} %
\usepackage{multicol}
\usepackage[linesnumbered,boxed,lined,ruled,vlined,noresetcount]{algorithm2e}
\usepackage{mathtools} %
\usepackage{cleveref}
\usepackage{multirow}
\usepackage{array}
\usepackage{balance}
\usepackage{rotating}
\usepackage{outlines} %
\usepackage{bm} %
\usepackage{latexsym} %
\usepackage{xspace} %
\usepackage{color}
\usepackage{makecell} %
\usepackage{amsthm} %
\usepackage[zerostyle=d]{newtxtt} %
\usepackage[T1]{fontenc}
\usepackage{xtab,afterpage}
\usepackage{pifont} %
\usepackage{listings}
\usepackage{lstautogobble}
\usepackage{tabularx}
\usepackage{xcolor}
\usepackage{algorithmic}
\usepackage{graphicx}
\usepackage{tikz}
\usetikzlibrary{positioning,arrows.meta,fit}
\usepackage{pgfplots}
\pgfplotsset{compat=1.18}
\usepgfplotslibrary{groupplots}
\usepackage{breqn}
\usepackage{ragged2e}

\let\oldnl\nl%
\newcommand{\nonl}{\renewcommand{\nl}{\let\nl\oldnl}}%

\definecolor{codegreen}{rgb}{0,0.6,0}
\definecolor{codegray}{rgb}{0.5,0.5,0.5}
\definecolor{codepurple}{rgb}{0.58,0,0.82}
\definecolor{backcolour}{rgb}{0.95,0.95,0.92}
\definecolor{ballblue}{rgb}{0.13, 0.67, 0.8}
\definecolor{babyblue}{rgb}{0.54, 0.81, 0.94}
\definecolor{bleudefrance}{rgb}{0.19, 0.55, 0.91}
\definecolor{awesome}{rgb}{1.0, 0.13, 0.32}
\definecolor{brilliantrose}{rgb}{1.0, 0.33, 0.64}
\definecolor{brightpink}{rgb}{1.0, 0.0, 0.5}

\newtheorem{theorem}{Theorem}

\theoremstyle{nonumberplain}
\newtheorem{proof*}{Proof}
\theoremstyle{example}

\newcommand{\cmark}{\ding{51}}%
\newcommand{\xmark}{\ding{55}}%

\newcommand{\sys}{\textsc{Anchor}\xspace}

\DeclareRobustCommand{\code}[1]{\texttt{\def\_{\textunderscore\allowbreak}#1}}

\newcommand{\cryptoprover}{CryptoProver\xspace}
\newcommand{\atmosphere}{Atmosphere\xspace}
\newcommand{\welder}{Welder\xspace}
\newcommand{\lion}{Lion\xspace}
\newcommand{\cortenmm}{CortenMM\xspace}
\newcommand{\power}{PoWER\xspace}
\newcommand{\dhcp}{DHCP server\xspace}

\newcommand{\ironspec}{IronSpec\xspace}
\newcommand{\verifast}{VeriFast\xspace}
\newcommand{\verus}{Verus\xspace}
\newcommand{\lean}{Lean\xspace}

\AtBeginDocument{%
\hypersetup{
  colorlinks,
  linkcolor={purple!50!black},
  citecolor={red!50!black},
  urlcolor={blue!80!black}
}
}

\begin{document}

\date{}

\title{\Large \bf \sys: Automated Generation of Specification and Proof for System Verification}

\author{
  \textnormal{Haoran Ding}\\
  MIT CSAIL
  \and
  \textnormal{Zhaoguo Wang}\\
  Shanghai Jiao Tong University
  \and
  \textnormal{Martin Rinard}\\
  MIT CSAIL
}

\makeatletter
\def\@maketitle{\newpage
 \vbox to 1.1in{
 \vspace*{\fill}
 \begin{center}%
  {\Large\bf \@title \par}%
  \vskip 0.2in
  {\large\it
   \lineskip .5em
   \begin{tabular}[t]{c}\@author
   \end{tabular}\par}%
 \end{center}%
 \par
 \vspace*{\fill}
 }
}
\makeatother

\maketitle

\begin{abstract}
We present \sys, a system that uses an LLM to generate specifications and
correctness proofs for software systems. Starting with specifications for
top level functions, \sys automatically generates and proves specifications
of invoked internal functions. Large software systems also invoke external
functions such as system calls and third party APIs. Verified systems
come with specifications for these external functions but these specifications
are typically trusted because the code is unavailable. For these external
function specifications \sys implements a {\em feasibility check} that identifies
specifications that must be incorrect because no function exists that implements
the specification.

We evaluate \sys on seven benchmarks: 1) five verified systems published
in top operating system conferences, 2) a verified DHCP
server from a private repository, and 3) the previously unverified kernel of the Lean
theorem prover. Our results show that all verified systems rely on
external functions with infeasible specifications, that these infeasible
specifications hide implementation bugs and system-level specification issues,
and that the negative effects of these bugs and issues include resource
leaks, system crashes, and memory safety violations. \sys also identifies
seven bugs and two top level specification issues as confirmed by the
Lean developers. Fixing these bugs and issues produces the first verification
of the Lean kernel.

\end{abstract}

\section{Introduction}
\label{sec:intro}

Program verification is a prominent mechanism for promoting correct
systems. Many standard verification approaches augment functions
$C$ with specifications in the form of preconditions $P$ and postconditions $Q$
(these specifications are often written as Floyd-Hoare triples $\{P\}\ C\ \{Q\}$~\cite{hoarelogic}).
Modular verification then verifies each function separately, proving the
precondition $P$ at each function invocation and assuming the postcondition
$Q$ at the following program point. Previous research highlights the challenge
of obtaining and proving such specifications --- the consistent finding
is that the specification and proof overhead is often much larger than the verified code itself~\cite{klein2009sel4,verus2024sosp,chen2025atmosphere}. The advent of modern coding agents/LLMs, which can generate code
at a scale that makes traditional code audits increasingly difficult, has increased
the relevance and importance of verification.

We distinguish three kinds of specifications: system-level, internal, and external.
{\em System-level specifications} apply to top-level functions, which are functions that users or other software invoke directly, such as system calls, request handlers, and library APIs.
They typically characterize desired system behavior, for example how a server should respond to requests.

Top-level functions typically invoke internal functions to perform parts of their work.
Obtaining {\em internal specifications} for these functions can be challenging because the specifications must satisfy two requirements at once. First, the specifications must be
strong enough to enable modular proofs of functions that call these internal functions.
Second, the specifications must be weak enough for the verification system to
verify that the internal function correctly implements its internal specification.

Finally, valid system-level verification also requires that invoked external functions (e.g., system calls and third party library APIs) satisfy their specifications.
Because the specifications of external functions are typically trusted but not
verified, an incorrect external specification can produce an invalid
verification, specifically when the system verifies but the verification
relies on the incorrect external specification.

\subsection{\sys Overview}

We present \sys, a system that uses an LLM to generate internal specifications and proofs (including proof annotations such as loop invariants) from given system-level and external specifications.
The insight is to use the system-level proof to drive the internal specification
generation process. \sys verifies functions in top down order, starting with system-level functions with their system-level specifications.
For each function, it generates proof annotations for the function and candidate specifications for the callee functions that it invokes.
\sys refines the annotations and candidate callee specifications
until the function verifies, then proceeds
on to the callees using the generated specifications as their verification targets.
Repeating this process propagates the requirements of the system-level specifications through successive levels of internal functions. If this process produces an internal specification
that verifies the caller but not the callee, it backtracks to obtain a new specification
for the callee.
This workflow enables the concurrent verification of functions whose callers all pass verification.

When a callee has several callers, this process can generate different specifications for the same function. Verifying each specification separately can repeat proof work, and that work can grow exponentially if each attempt generates new specifications for the next level of callees. \sys therefore combines the specifications generated from multiple callers into one specification for the callee, using a principled combination method without LLMs. We prove that the combination preserves the guarantees needed by every caller, then verify the callee's implementation once against the combined specification.

Finally, \sys uses a {\em feasibility} property to address the problem of incorrect external function specifications. A specification is
{\em feasible} if there exists some implementation that satisfies it.
An infeasible specification is therefore incorrect, regardless of how
the external function is implemented. Feasibility provides a
way to detect specification bugs without verifying the external
functions. \sys therefore checks all external function specifications for
feasibility.

\subsection{Experimental Results}

We evaluate \sys on 1) five verified systems published in top operating system
conferences, 2) a verified DHCP server from a private repository,
and 3) the kernel of the Lean theorem prover~\cite{demoura2021lean4}.\footnote{This is the main Lean theorem prover commit id d48866d written in C++.}
We evaluate \sys on the verified systems by erasing the internal specifications, then asking \sys to generate internal specifications that verify the system-level specifications.\footnote{A potential concern is that the verified systems,
including the internal specifications, may be in the LLM training data. This is not the case for the DHCP server, which is available only in a private repository, and
for the Lean kernel, for which we present the first verification.}
We identify several key results:
\begin{itemize}
\item {\bf Invalid Verifications:} Every one of the verified
systems has at least one infeasible external function specification.
Moreover, the verification of every one of these
systems is invalid --- after correcting the incorrect external function specifications, the systems no longer verify.

\item {\bf Bugs and Issues in Verified Systems:}
The infeasible external function specifications hid implementation bugs
in two of the six verified systems, system-level specification
issues in two of the six, and both in one of the six.
We have inputs that show that these bugs can have serious consequences including
resource leaks, system crashes, and memory-safety violations.
With corrected external function
specifications, these five systems verify only after all of these bugs
and issues were fixed. The remaining system (\dhcp) verifies with the
addition of several new type invariants.

\item {\bf Bugs and Issues in the Lean Kernel:} Unlike the verified systems, no previous
verification of the Lean Kernel exists.\footnote{We acknowledge the Lean4Lean project~\cite{carneiro2024lean4lean},
which is verifying a Lean translation of the Lean kernel. It is our understanding
that the Lean4Lean kernel verification is in progress but not yet finished.}
Our first attempted verification of the Lean
kernel identified seven bugs and two system-level specification
issues as confirmed by the Lean developers, with five of the
bugs already fixed by the Lean developers. We also corrected two
of the bugs ourselves.

\item {\bf First Lean Kernel Verification:}
When these bugs and issues were fixed, the
proof annotations and internal specifications that \sys generated produced the first
successful verification of the Lean kernel.
\end{itemize}

We compare \sys with the recent work \cryptoprover~\cite{sun2026cryptoprover} developed by the company \&Truth.
It is the closest related work among existing LLM-assisted verifiers~\cite{yang2025autoverus,mugnier2025laurel,qin2025hotos,zhang2024selene,zhang2026autoreal,chen2024safe,yang2026exverus,li2026tpls,he2026neurosymbolic,li2026goedelcodeprover,di2026reducing,wang2025prometheus,ye2026verina,ye2026vero,yang2026verusagebench,sun2027vero,wang2026preguss,lin2026verdict,ma2025specgen,sun2026cryptoprover,wen2024autospec,sun2026veristruct,ma2026specsyn,xia2026symgpt,wang2024smartinv,cao2026i3dp}.
\cryptoprover uses an agentic loop to repeatedly revise function specifications and proofs until all functions verify. In comparison with CryptoProver,
\sys executes significantly faster --- \sys takes between 0.77 and 3.38 hours to verify
the five verified systems, while CryptoProver requires between
1.81 and 11.96 hours, 1.2 to 10.0 times as long. CryptoProver also fails to verify the DHCP
server, and it cannot verify the C++ code of the Lean kernel, because it supports only Rust code verified with \verus~\cite{verus2024sosp}.
Token consumption on the five verified systems is comparable: 60.0 to 398.4 million tokens for \sys
and 40.4 to 400.4 million tokens for CryptoProver. On the DHCP server, CryptoProver consumes
764.7 million tokens, 2.7 times as many as \sys, without completing verification. We attribute the more efficient \sys verification to its top down structure, its technique for combining callee specifications,
and the fact that \cryptoprover attempts to verify multiple functions in a
single verification attempt --- \cryptoprover uses a relatively unstructured agent driven algorithm to choose the function
specification and verification order, and does not combine specifications
from multiple callers of the same callee, and works with sets of functions
in a single verification attempt.

\subsection{Contributions}

This paper makes the following contributions:
\begin{itemize}[leftmargin=*,nosep]

\item {\bf Feasibility:} It identifies ghost state as a key reason for infeasible
external specifications and defines a feasibility property for specifications that include ghost state.

\item {\bf Top Down Workflow and Specification Combination:} A top-down verification workflow that derives internal specifications from caller requirements and combines them without an LLM while provably preserving the guarantees needed by every caller.

\item {\bf Experimental Results:} Our evaluation finds 55 infeasible external
specifications in five published verified systems and one in a verified DHCP server.
These infeasible specifications invalidate the existing verifications, with some combination of proof annotation updates, implementation updates, and system-level specification updates required for the systems to verify with updated external specifications.

It also identifies nine Lean kernel bugs, with seven bugs confirmed by the Lean developers.
When these bugs and system-level specification
issues are fixed, we produce the first verification of the Lean kernel.
\end{itemize}

\section{Problem and Motivation}
\label{sec:background}

This paper focuses on specifications defined in Floyd-Hoare logic~\cite{hoarelogic}, the foundation of program verification.
It defines the specification of the program $C$ as a triple $\{P\}\ C\ \{Q\}$.
The pre-condition $P$ and the post-condition $Q$ are formulas over program state, such as variable values and heaps.
The triple means that if $P$ holds before $C$ executes, then $Q$ always holds after executing $C$.

\begin{figure}[t]
\centering
\begin{lstlisting}
// External function
fn parse_usize(s: &str) -> (r: Option<usize>)
  ensures r is Some ==>
    s@ == int_to_string(r->0),
  ensures r is None ==> forall |i: nat|
    s@ != int_to_string(i),

// Internal function
fn should_delete(id: &str, n: usize)
  -> (del: bool)
  ensures del == exists |i: nat|
    id@ == int_to_string(i) && i >= n,
{
  match parse_usize(id) {
    Some(i) => i >= n,
    None => false,
  }
}
\end{lstlisting}
\caption{An infeasible specification of an external function, simplified from the verified cluster management controller \welder~\cite{cai2026welder}.}
\label{fig:external-motivation}
\end{figure}

\subsection{External Function Specifications}
\label{subsec:bg:external}

The major challenge is how to check the specifications for external functions without verifying their implementations, which lie outside the software that users want to verify.
Verification experts usually write these specifications by hand and audit whether they capture the intended behavior, but audits can miss bugs.
Incorrect specifications can let a buggy program pass verification.

\paragraph{Example.}
\Cref{fig:external-motivation} shows an example simplified from \welder~\cite{cai2026welder}, a verified cluster management controller.
The examples in this paper are written in \verus, in which \code{requires} clauses define pre-conditions and \code{ensures} clauses define post-conditions.
A function without \code{requires} clauses has the pre-condition \code{true}.
\code{==>} denotes implication.
\code{r->0} denotes the value inside \code{Some(...)}.
The controller names each replica of a service with an integer string \code{id}, and the internal function \code{should\_delete} must return \code{true} exactly when \code{id} is the decimal form of a number \code{i >= n}.
\code{should\_delete} invokes the external function \code{parse\_usize}, whose specification says that the function returns \code{Some(i)} only if the input string is the decimal form of \code{i}.
The specification also says that \code{parse\_usize} returns \code{None} only if the input string is the decimal form of no natural number.
The specification of \code{parse\_usize} is buggy, because a \code{usize} cannot represent integers larger than \code{usize::MAX}.
For the decimal form of such an integer, the specification allows neither \code{Some} nor \code{None}, so no function can satisfy the specification.
The fix allows \code{None} for these strings by adding \code{i <= usize::MAX ==>} to the post-condition for \code{None}.
\code{should\_delete} then fails verification, and the failure reveals the bug of \code{should\_delete}: for an \code{id} whose number exceeds \code{usize::MAX}, the function returns \code{false}.
Thus, the replica named by that \code{id} is never deleted, although its number is larger than \code{n}.
The buggy specification of \code{parse\_usize} hides this bug, because \code{should\_delete} passes verification by assuming that specification.

\paragraph{Limitations of existing work.}
Existing work checks specification quality through sanity checks, developer-written properties, and mutation testing.
For example, \ironspec's~\cite{goldweber2024ironspec} mutation-testing method requires an implementation and a proof that it satisfies the specification.
This requirement limits its use for external functions, whose implementations may be unavailable or difficult to verify.
IronSpec also provides sanity checks and developer-written spec-testing proofs that do not require an implementation.
These check for underconstrained behavior or compare the specification with the developer's expectations.
Our goal is to detect specification bugs using only the specification, with no false positives.
We report a bug only when a machine-checked proof establishes that no function can satisfy the specification, so a report needs no manual confirmation.

\subsection{Internal Function Specifications}
\label{subsec:bg:internal}

The major challenge is how to generate a specification for each internal function such that the system-level specification is proved.
It is challenging because each specification must meet two requirements at once; if it misses either, verification fails even when the code has no bug, producing a false positive.
First, the function's implementation must satisfy its specification unless it has bugs.
Second, each caller of the function must pass verification against the caller's own specification, assuming the specification of the function.
Consider a callee $f$ invoked by a caller $g$ whose implementation $C_1; f(); C_2$ executes code $C_1$, invokes $f$, and then executes code $C_2$.
The specification of $g$ consists of the pre-condition $P_g$ and the post-condition $Q_g$.
The requirement is formalized as:
\begin{equation}
\{P_g\}\ C_1\ \{P_f\} \ \wedge \ \{Q_f\}\ C_2\ \{Q_g\}
\label{eq:bg:caller-constraint}
\end{equation}
It means:
1) before invoking $f$, the program state must satisfy $P_f$;
2) after $f$ returns, executing subsequent code from the state satisfying $Q_f$ will produce a state satisfying $Q_g$.

\begin{figure}[t]
\centering
\begin{lstlisting}
fn new_container(quota: usize, child: usize)
  -> (r: (usize, usize))
  requires child <= quota,
  ensures r.0 + r.1 == quota,
{
  let parent = charge_quota(quota, child);
  (parent, child)
}

fn charge_quota(q: usize, n: usize)
  -> (r: usize)
  ensures r <= q
{
  if n <= q { q - n } else { q }
}
\end{lstlisting}
\caption{An example of specifications for internal functions, simplified from the verification of the microkernel \atmosphere~\cite{chen2025atmosphere} by \cryptoprover~\cite{sun2026cryptoprover}.}
\label{fig:internal-motivation}
\end{figure}

\paragraph{Example.}
\Cref{fig:internal-motivation} shows an example simplified from the verification of the microkernel \atmosphere~\cite{chen2025atmosphere} by previous work \cryptoprover~\cite{sun2026cryptoprover}.
The caller \code{new\_container} moves \code{child} pages of quota from a parent container to a new child.
The pre-condition of \code{new\_container} guarantees enough quota, and its post-condition ensures that the two quotas sum to the original one.
The callee \code{charge\_quota} deducts \code{n} pages from the quota \code{q} if the quota suffices, and otherwise it returns \code{q} unchanged.
The generated specification of \code{charge\_quota}, \code{ensures r <= q}, lets this callee pass verification.
However, \code{new\_container} fails verification, because \code{r <= q} does not define how many pages are deducted, and the post-condition of \code{new\_container} needs this number.
Yet \code{new\_container} has no bug: both functions pass verification if the specification of \code{charge\_quota} becomes \code{requires n <= q} and \code{ensures r == q - n}.

\paragraph{Limitations of existing work.}
Previous works have made great progress in LLM-assisted verification~\cite{yang2025autoverus,mugnier2025laurel,qin2025hotos,zhang2024selene,zhang2026autoreal,chen2024safe,yang2026exverus,li2026tpls,he2026neurosymbolic,li2026goedelcodeprover,di2026reducing,wang2025prometheus,ye2026verina,ye2026vero,yang2026verusagebench,sun2027vero,wang2026preguss,lin2026verdict,ma2025specgen,sun2026cryptoprover,wen2024autospec,sun2026veristruct,ma2026specsyn}.
The recent work \cryptoprover is the closest one to \sys, which targets verifying a codebase against the given system-level specification.
It searches for internal functions' specifications in an agentic loop: an LLM revises specifications of failing functions and runs the verifier.
This loop can verify codebases with thousands of lines, but later specification changes can invalidate earlier verification results.
In our \atmosphere experiment, \cryptoprover changed the specifications of already verified functions 44 times.
Previously verified functions failed verification again 24 times.
Each recovery repeats proof work, which costs LLM tokens and verification time.

\section{Our Approach}
\label{subsec:bg:approach}

\sys addresses the two specification problems in \Cref{sec:background}.
It checks external specifications for feasibility and generates internal specifications through a progressive verification workflow.

\paragraph{Detecting buggy specifications via feasibility.}
Our insight is that a correct specification must be feasible: there must exist a function that satisfies it.
For a pre-condition $P$ and post-condition $Q$, feasibility means
\begin{equation}
\exists f.\ \{P\}\ f\ \{Q\}
\label{eq:feasibility-def}
\end{equation}
Here, $f$ maps an initial program state to a final state.
Proving feasibility by finding such a function can be difficult.
\sys therefore checks an equivalent property of $P$ and $Q$ (\Cref{sec:feasibility}) without constructing an implementation.

\begin{algorithm}[t]
\setcounter{AlgoLine}{0}
\caption{Verification workflow}
\label{alg:progressive}
\footnotesize
    \let\oldgets\gets
    \renewcommand{\gets}{\textbf{:= }}
    \tt
    \nonl\textbf{Input:} Functions $F$, system-level specifications $\mathit{SysSpec}$ \\
    \nonl\underline{Verify}($F$, $\mathit{SysSpec}$): \\
    \ \ $\mathit{Spec}$ \gets $\mathit{SysSpec}$; $\mathit{Done}$ \gets $\emptyset$ \label{alg:prog:init} \\
    \ \ \textbf{while} $\exists f \in F \setminus \mathit{Done}.$ \\
    \nonl\ \ \ \ \ \ $f \in \mathrm{dom}(\mathit{SysSpec}) \vee \mathit{caller}(f) \in \mathit{Done}$ \textbf{do} \label{alg:prog:ready} \\
    \ \ \ \ $\mathit{CalleeSpecs}$ \gets LLMVerify($f$, $\mathit{Spec}[f]$) \label{alg:prog:llm} \\
    \ \ \ \ \textbf{for} $h \in \mathit{callees}(f) \setminus \mathrm{dom}(\mathit{SysSpec})$ \textbf{do} \\
    \ \ \ \ \ \ $\mathit{Spec}[h]$ \gets $\mathit{CalleeSpecs}[h]$ \label{alg:prog:record} \\
    \ \ \ \ $\mathit{Done}$ \gets $\mathit{Done} \cup \{f\}$ \label{alg:prog:done} \\
    \let\gets\oldgets
\normalsize
\end{algorithm}

\paragraph{Progressive verification workflow.}
\sys starts with the given system-level specifications and verifies functions from callers to callees.
This order lets each caller's proof guide the specifications generated for its callees.
\Cref{alg:progressive} illustrates the workflow with one caller per function that is not top-level.
Each iteration selects an unverified function $f$ that is a top-level function or has a verified caller (line~\ref{alg:prog:ready}).
\code{LLMVerify} uses an LLM to generate proof annotations for $f$ and specifications for its internal callees (line~\ref{alg:prog:llm}).
The proof of $f$ assumes these callee specifications.
After the proof passes, \sys records the callee specifications and adds $f$ to $\mathit{Done}$ (lines~\ref{alg:prog:record} and~\ref{alg:prog:done}).
Subsequent iterations verify the callee implementations against the generated specifications.
When multiple callers expect the callee to satisfy different specifications, \sys combines them into a single specification (\Cref{sec:combination}).
The given system-level specifications remain fixed throughout the workflow.
\Cref{sec:workflow} describes how \sys handles recursive functions.

\section{Feasibility of Specifications}
\label{sec:feasibility}

\paragraph{Existing work on feasibility.}
Previous work~\cite{Morgan1988} expresses feasibility as a property of the pre-condition $P$ and post-condition $Q$:
\begin{equation}
\forall s.\ (P(s)\rightarrow\exists s'.\ Q(s,s')).
\label{eq:feasibility1}
\end{equation}
Here, $s$ and $s'$ are the initial and final program states.
\Cref{eq:feasibility1} means that for every initial state that satisfies the pre-condition, some final state satisfies the post-condition.
This property is equivalent to feasibility (\Cref{eq:feasibility-def}):
\begin{equation}
\exists f.\ \forall s.\ (P(s)\rightarrow Q(s,f(s))).
\label{eq:feasibility2}
\end{equation}
A function $f$ satisfying the specification provides such a final state for every permitted initial state.
Conversely, choosing one allowed final state for each permitted initial state defines a function that satisfies the specification.
For other initial states, the function can return any value because the pre-condition does not hold.

\paragraph{Challenges posed by ghost states.}
Systems verification often uses ghost state to describe program behavior abstractly~\cite{verus,ralf2015iris}.
Ghost state exists only in specifications and proofs and is erased during compilation.
A function can therefore read only its concrete state, such as its variables and heap.
A specification that requires the function to distinguish two ghost states with the same concrete state can be infeasible.

\Cref{fig:feasibility-motivation}, adapted from the verified microkernel \atmosphere~\cite{chen2025atmosphere}, illustrates this problem with a linked list.
The structure \code{List} stores its elements in the array \code{nodes}.
Each node holds a value \code{val} and the index \code{next} of the next node; \code{head} identifies the first node.
These fields form the concrete state.
The ghost field \code{view} records the list's elements as a sequence, which specifications and proofs can use.
The example assumes a valid finite list and omits indexing and memory-safety details.
The function \code{decode} reads the concrete list and gives its elements in order.
The invariant \code{wf} requires \code{view} to equal this sequence.

The specification of \code{front\_bad} requires a non-empty \code{view} and says that the function returns \code{view[0]}.
However, its pre-condition omits \code{wf}, so \code{view} need not match the concrete list.
The same concrete list can then have \code{view = [1]} or \code{view = [2]}.
The specification requires different return values in these two cases, but the function sees the same concrete state in both, so no function can satisfy the specification.
The specification of \code{front\_fixed} adds \code{wf} to the pre-condition.
This condition ensures that \code{view[0]} equals \code{nodes[head].val}, so returning that value satisfies the specification.

\begin{figure}[t]
\centering
\begin{lstlisting}
struct Node { val: u64, next: usize }

struct List {
  nodes: [Node; N],      // Concrete state
  head: usize,           // Concrete state
  ghost view: Seq<u64>,  // Ghost state
}

// Assume a valid finite concrete list; decode returns its values from head in order.
spec fn wf(self: &List) -> bool {
  self.view == decode(self.nodes, self.head)
}

// An infeasible specification
fn front_bad(self: &List) -> (r: u64)
  requires self.view.len() > 0,
  ensures r == self.view[0],
{ self.nodes[self.head].val }

// A feasible specification
fn front_fixed(self: &List) -> (r: u64)
  requires self.wf(), self.view.len() > 0,
  ensures r == self.view[0],
{ self.nodes[self.head].val }
\end{lstlisting}
\caption{Schematic linked-list specifications using ghost state, adapted from the verified microkernel \atmosphere~\cite{chen2025atmosphere}. Concrete-list validity and memory-safety details are omitted.}
\label{fig:feasibility-motivation}
\end{figure}

Applying \Cref{eq:feasibility1} to both concrete and ghost state ignores this restriction on what a function can read.
If each program state is a pair $(s,t)$ of concrete state $s$ and ghost state $t$, the property becomes
\begin{equation}
\forall s.\ \forall t.\ \bigl(P(s,t)\rightarrow\exists s'.\ \exists t'.\ Q(s,t,s',t')\bigr).
\label{eq:feasibility-local}
\end{equation}
This property allows a separate final concrete state $s'$ for each initial ghost state $t$, so the function's result may depend on information that the function cannot read.
For \code{front\_bad}, choosing \code{r = view[0]} satisfies this property for every non-empty \code{view}, even though no function can return that value for all permitted ghost states.
Checking only whether the post-condition is satisfiable has the same problem: \code{r == view[0]} is satisfiable, but the specification is infeasible.

\paragraph{Ghost state aware feasibility.}
For each initial concrete state, a feasible specification must allow one final concrete state that works for every permitted initial ghost state.
We express this requirement using only the specification and call it \emph{ghost state aware feasibility}:
\begin{equation}
\forall s.\ \exists s'.\ \forall t.\ \bigl(P(s,t)\rightarrow\exists t'.\ Q(s,t,s',t')\bigr).
\label{eq:feasibility}
\end{equation}
For each initial concrete state $s$, \Cref{eq:feasibility} requires a final concrete state $s'$.
This same $s'$ must work for every initial ghost state $t$ allowed by the pre-condition.
For each such $t$, there must be a final ghost state $t'$ that satisfies the post-condition.
Placing $\exists s'$ before $\forall t$ ensures that the choice of $s'$ cannot depend on $t$.
Without ghost state, \Cref{eq:feasibility} reduces to the classical property in \Cref{eq:feasibility1}.
To check an external function's specification, \sys asks an LLM to prove \Cref{eq:feasibility} or its negation.
The verifier checks the generated proofs.
An accepted proof of the property establishes feasibility, while an accepted proof of its negation establishes infeasibility.

For example, the function \code{front\_bad} leaves the list unchanged, so the post-condition constrains only the return value \code{r}.
The feasibility property becomes
\begin{align}
&\forall\,\mathit{nodes},\mathit{head}.\ \exists r.\ \forall\,\mathit{view}. \nonumber\\
&\quad \lvert\mathit{view}\rvert > 0 \rightarrow r = \mathit{view}[0]. \label{eq:front-bad-feasible}
\end{align}
Here, $\lvert\mathit{view}\rvert$ denotes the sequence length.
To refute \Cref{eq:front-bad-feasible}, the LLM chooses a one-element sequence whose element differs from \code{r}.
This sequence satisfies the pre-condition but violates the post-condition.
The verifier accepts this proof, so the specification of \code{front\_bad} is infeasible.
For \code{front\_fixed}, adding \code{wf} to the pre-condition gives
\begin{align}
&\forall\,\mathit{nodes},\mathit{head}.\ \exists r.\ \forall\,\mathit{view}. \nonumber\\
&\quad \mathit{view} = \operatorname{decode}(\mathit{nodes},\mathit{head})
    \wedge \lvert\mathit{view}\rvert > 0 \nonumber\\
&\qquad \rightarrow r = \mathit{view}[0]. \label{eq:front-fixed-feasible}
\end{align}
The LLM proves \Cref{eq:front-fixed-feasible} by choosing the first element of the decoded list as \code{r}.
If the decoded list is empty, any \code{u64} suffices because the pre-condition cannot hold.
The verifier accepts this proof, so the specification of \code{front\_fixed} is feasible.

We proved in \lean that a specification is ghost state aware feasible exactly when some function satisfies it.
\begin{theorem}
\label{thm:feasibility}
For every pre-condition $P$ and post-condition $Q$,
\[
\begin{aligned}
&\forall s.\ \exists s'.\ \forall t.\ \bigl(P(s,t)\rightarrow\exists t'.\ Q(s,t,s',t')\bigr)\\
&\quad\iff\ \exists f.\ \{P\}\ f\ \{Q\}.
\end{aligned}
\]
\end{theorem}
In the theorem, $\{P\}\ f\ \{Q\}$ means
\begin{equation}
\forall s.\ \forall t.\ \bigl(P(s,t)\rightarrow\exists t'.\ Q(s,t,f(s),t')\bigr).
\label{eq:triple-ghost}
\end{equation}
The theorem can be proved in both directions.
\begin{itemize}
\item \emph{($\Rightarrow$) Ghost state aware feasibility implies feasibility.}
Assume ghost state aware feasibility holds.
For each initial concrete state $s$, choose a final concrete state $s'$ that works for every initial ghost state $t$ satisfying $P(s,t)$.
Define $f(s)=s'$.
For each such $t$, the property guarantees a final ghost state $t'$ satisfying $Q(s,t,f(s),t')$.
Thus, $f$ satisfies \Cref{eq:triple-ghost}, establishing feasibility.

\item \emph{($\Leftarrow$) Feasibility implies ghost state aware feasibility.}
Assume a function $f$ satisfies \Cref{eq:triple-ghost}.
For each initial concrete state $s$, choose $s'=f(s)$.
This choice depends only on $s$, not on the initial ghost state $t$.
For every $t$ satisfying $P(s,t)$, \Cref{eq:triple-ghost} guarantees a final ghost state $t'$ satisfying $Q(s,t,s',t')$.
These choices establish ghost state aware feasibility.
\end{itemize}

In addition to external specifications, generated internal specifications should also be feasible.
The following theorem lets \sys skip the feasibility check for the internal specifications of non-recursive functions.
\begin{theorem}
\label{thm:feasibility-compose}
Suppose a program has a finite acyclic invocation graph (no recursive functions) and every external specification is feasible.
Suppose sound modular verification proves each internal function to be correct assuming its callees' specifications.
Then, the generated specification for each internal function is feasible.
\end{theorem}
The theorem can be proved by induction on a function's height in the invocation graph, defined as the maximum number of calls along a path starting at that function.

\emph{Base case.}
A function of height zero has no callees.
If it is external, its specification is feasible by assumption.
If it is internal, its proof has no callee assumptions, so the function itself satisfies its specification, establishing feasibility.

\emph{Inductive case.}
Consider an internal function $f$ of height $h>0$.
The inductive hypothesis is that every function of height less than $h$ has a feasible specification.
Each callee of $f$ has smaller height, so there exists a function that satisfies its specification.
Replacing the callees with these functions satisfies all callee assumptions in $f$'s modular proof.
Thus, there is a function satisfying $f$'s specification, which is feasible.

\section{Combination of Specifications from Callers}
\label{sec:combination}

\begin{figure}[t]
\centering
\begin{lstlisting}
fn map_pages(free: usize, n: usize)
  -> (r: (usize, usize))
  requires n <= free,
  ensures r.0 + r.1 == free, r.1 == n,
{
  let left = reserve(free, n);
  let used = free - left;
  (left, used)
}

fn try_map(free: usize, n: usize)
  -> (r: (bool, usize))
  ensures r.0 ==> r.1 <= free,
  ensures !r.0 ==> r.1 == free,
{
  let ok = n <= free;
  let left = reserve(free, n);
  (ok, left)
}

fn reserve(free: usize, n: usize)
  -> (r: usize)
  // spec1 (from map_pages):
  //   requires n <= free
  //   ensures r == free - n
  // spec2 (from try_map):
  //   ensures r <= free
  //   ensures n > free ==> r == free
  // Combined specification:
  requires n <= free || true,
  ensures n <= free ==> r == free - n,
  ensures true ==> r <= free,
  ensures true ==> (n > free ==> r == free),
{
  if n <= free {
    free - n
  } else {
    free
  }
}
\end{lstlisting}
\caption{An example of different specifications from two callers for the same callee. The \code{requires} and \code{ensures} clauses of \code{reserve} are the combined specification.}
\label{fig:combination-example}
\end{figure}

An internal function often has several callers, each of which may need a different guarantee from it.
\sys combines the specifications generated for all callers so that the callee can be verified against one specification.

\paragraph{One specification must support every caller.}
Consider a function $f$ with callers $g_1, \ldots, g_n$.
Each caller $g_i$ executes code $C_{i,1}$, invokes $f$, and then executes code $C_{i,2}$.
The specification of $g_i$ consists of the pre-condition $P_{g_i}$ and the post-condition $Q_{g_i}$.
The problem is to find a pre-condition $P$ and a post-condition $Q$ for $f$ that support both proof steps for every caller $g_i$:
\begin{equation}
\{P_{g_i}\}\ C_{i,1}\ \{P\}
\ \wedge\
\{Q\}\ C_{i,2}\ \{Q_{g_i}\}.
\label{eq:combination-goal}
\end{equation}
Before invoking $f$, each caller must establish the pre-condition $P$.
After $f$ returns, its post-condition $Q$ must let the remaining code establish the caller's own post-condition.
The caller can also use facts it established about the state before the call, as in \Cref{eq:bg:caller-constraint}.

\Cref{fig:combination-example} illustrates why one caller's specification may not suffice for another.
The callee \code{reserve} allocates \code{n} pages if enough pages are free, leaves the allocation unchanged otherwise, and returns the number of remaining free pages.
\code{map\_pages} invokes \code{reserve} only when \code{n <= free}, and the proof of \code{map\_pages} needs \code{reserve} to ensure \code{r == free - n}.
The LLM therefore generates \code{spec1} while verifying \code{map\_pages}.
However, \code{try\_map} may invoke \code{reserve} with \code{n > free}, which violates the pre-condition of \code{spec1}.
For \code{try\_map}, the LLM instead generates \code{spec2}, which has no pre-condition.
It ensures that the number of free pages does not increase and remains unchanged if the request fails.
These guarantees suffice for \code{try\_map} but do not describe how many pages a successful request allocates.
Thus, \code{map\_pages} cannot use \code{spec2} to prove that it allocates exactly \code{n} pages (\code{r.1 == n}).

An intuitive approach is to verify a callee against its $n$ callers' specifications separately.
However, this requires $n$ verifications of the same function.
If each verification generates new specifications for its callees, repeated verification may propagate to those functions.

\paragraph{Principle of specification combination.}
Combining the callers' specifications into one specification for the callee avoids these repeated verifications.
Suppose the LLM generates $(P_i,Q_i)$ for $f$ while verifying caller $g_i$, and this specification lets $g_i$ satisfy \Cref{eq:combination-goal}.
Let $s$ and $t$ be the initial concrete and ghost states, and let $s'$ and $t'$ be the final concrete and ghost states.
The combined specification is
\begin{equation}
P_{\mathsf{all}}(s,t)\coloneqq\bigvee_{i=1}^{n}P_i(s,t),
\label{eq:combined-pre}
\end{equation}
\begin{equation}
Q_{\mathsf{all}}(s,t,s',t')\coloneqq
\bigwedge_{i=1}^{n}\bigl(P_i(s,t)\rightarrow Q_i(s,t,s',t')\bigr).
\label{eq:combined-post}
\end{equation}
The combined pre-condition joins the $P_i$ with logical OR, so it accepts every input permitted by any caller's specification.
The combined post-condition joins the implications $P_i \rightarrow Q_i$ with logical AND.
Each implication requires $Q_i$ after the call whenever $P_i$ held before the call.
\sys constructs these formulas directly from the generated specifications, without an LLM.

For example, in \Cref{fig:combination-example}, the \code{requires} and \code{ensures} clauses of \code{reserve} are the combined specification of \code{spec1} and \code{spec2}.
Because \code{spec2} has no pre-condition, the combined pre-condition is \code{n <= free || true}, which is equivalent to \code{true}.
The guarantee from \code{spec1} becomes \code{n <= free ==> r == free - n}.
The two guarantees from \code{spec2} apply to every input because its pre-condition is \code{true}.
The implementation satisfies this combined specification, which supports both callers.

We proved in \lean that the combined specification supports every caller whose own generated specification does.

\begin{theorem}
\label{thm:combination}
If each specification $(P_i,Q_i)$ satisfies the caller obligations in \Cref{eq:combination-goal} for $g_i$, then $(P_{\mathsf{all}},Q_{\mathsf{all}})$ satisfies them for every caller.
\end{theorem}

Before invoking $f$, caller $g_i$ establishes $P_i$, which also satisfies the combined pre-condition $P_{\mathsf{all}}$.
After the call, $Q_{\mathsf{all}}$ guarantees $P_i \rightarrow Q_i$.
Because $P_i$ held before the call, the caller can rely on $Q_i$ to complete its original proof.

The callee must still be verified against the combined specification, which can be infeasible if callers impose conflicting requirements.
For example, another caller might require \code{r == free} under \code{n <= free}; when \code{0 < n <= free}, this conflicts with \code{spec1}'s requirement \code{r == free - n}.
Each case is individually feasible, but their combination is infeasible.

\section{Per-Function Verification}
\label{sec:workflow}

\begin{algorithm}[t]
\setcounter{AlgoLine}{0}
\caption{Verifying one function (LLMVerify in \Cref{alg:progressive})}
\label{alg:verifyfunc}
\footnotesize
    \let\oldgets\gets
    \renewcommand{\gets}{\textbf{:= }}
    \tt
    \nonl\textbf{Input:} Function $f$ and specifications $\mathit{Specs}$.\\
    \nonl\textbf{Output:} Status $R$, specification $S_f$, and proof $\mathit{Proof}$.\\
    \nonl\underline{LLMVerify}($f$, $\mathit{Specs}$): \\
    \ \ \textbf{if} $f \in \mathrm{dom}(\mathit{SysSpec})$ \textbf{then} \\
    \ \ \ \ $S_f$ \gets $\mathit{SysSpec}[f]$ \\
    \ \ \textbf{else} \\
    \ \ \ \ $S_f$ \gets Combine($\mathit{Specs}$) \label{alg:vf:combine} \\
    \ \ $R$ \gets $\bot$; $\mathit{Err}$ \gets $\emptyset$ \\
    \ \ \textbf{while} $R \notin \{\text{verified}, \text{unprovable}\}$ \textbf{do} \label{alg:vf:retry} \\
    \ \ \ \ $\mathit{Proof}$ \gets ProveByLLM($f$, $S_f$, $\mathit{Err}$) \label{alg:vf:llm} \\
    \ \ \ \ ($R$, $\mathit{Err}$) \gets Check($f$, $S_f$, $\mathit{Proof}$) \label{alg:vf:check} \\
    \ \ \textbf{if} $R = $ unprovable \textbf{then} \\
    \ \ \ \ ($R$, $S_f$, $\mathit{Proof}$) \gets Backtrack($f$, $S_f$, \label{alg:vf:backtrack} \\
    \nonl\ \ \ \ \ \ $\mathit{Spec}$, $\mathit{CalleeSpec}$, $\mathit{Proofs}$, $\mathit{Done}$) \\
    \ \ \textbf{if} $R \ne$ verified \textbf{then} \\
    \ \ \ \ \textbf{return} (unresolved, $\bot$, $\bot$) \\
    \ \ \textbf{return} (verified, $S_f$, $\mathit{Proof}$) \label{alg:vf:return} \\
    \let\gets\oldgets
\normalsize
\end{algorithm}

\Cref{alg:verifyfunc} implements the \code{LLMVerify} step of \Cref{alg:progressive}.
For a top-level function, $S_f$ is its fixed system-level specification.
For other functions, \code{Combine} constructs $S_f$ from the specifications generated while verifying their callers (line~\ref{alg:vf:combine}).

The LLM receives $f$'s implementation, $S_f$, and the declarations needed by the code and proof.
The proof of $f$ assumes its callees' specifications; the callee implementations are verified separately.
For Rust/\verus, each task uses a separate file containing $f$ and declarations of its callees with their specifications.
\code{ProveByLLM} generates proof annotations for $f$ and specifications for its internal callees (line~\ref{alg:vf:llm}).
System-level and external specifications remain fixed, including when their functions appear as callees.
\code{Check} validates the generated proof (line~\ref{alg:vf:check}) and returns feedback for the next attempt (line~\ref{alg:vf:retry}).
The loop ends when the proof passes or the LLM reports that the specification needs revision.
The algorithm labels the latter result \code{unprovable}.
This is the LLM's diagnosis, not a proof that the specification is impossible to satisfy.

\sys records the specifications and assumptions used by each accepted proof so that later changes can be checked against them.
$\mathit{Spec}[f]$ stores $f$'s current specification, and $\mathit{Proofs}[f]$ stores its checked proof.
$\mathit{CalleeSpec}[c][f]$ stores the specification of $f$ assumed by caller $c$.
$\mathit{Done}$ contains functions whose proofs have been accepted.
Each recorded proof must establish its function's current specification.
Each callee's current specification must still allow the calls made by the function and provide the guarantees used by its proof.
These requirements ensure that a proof uses assumptions supported by the current callee specifications, even before the callees are verified.

\paragraph{Revising generated specifications.}
A generated specification may let a caller pass verification but be too strong for the callee's implementation.
\code{Backtrack} then attempts to revise the specification (line~\ref{alg:vf:backtrack}).
Only generated internal specifications may change.
If a revised specification no longer provides a guarantee used by a caller, revision continues to that caller and rechecks its proof.
If revising a caller strengthens a specification of an already verified callee, that callee must also be rechecked.

After rechecking a proof, \sys extracts its callee specifications with \code{GetSpec} and updates the corresponding $\mathit{CalleeSpec}$ entries.
It recomputes combined specifications from these entries and updates $\mathit{Spec}$ and $\mathit{Proofs}$.
A function stays in $\mathit{Done}$ only if its proof remains valid under these updated specifications.
Revision succeeds only after \code{Check} accepts all affected proofs and these conditions hold.
The outer workflow records the returned specification and proof (line~\ref{alg:vf:return}), along with the callee specifications, before marking $f$ complete.
If revision fails, the result is \code{unresolved}, and functions whose proofs are no longer valid cannot remain in $\mathit{Done}$.
Neither proof search nor revision is guaranteed to finish or find a proof.

\paragraph{Coordinating concurrent verification and revision.}
Internal functions ordinarily become ready after all callers have been verified, so ready functions do not call one another and can be verified concurrently.
Because revisions may change shared specifications, \sys locks the affected records.
A revision holds the relevant locks while rechecking affected proofs and updating their specifications, assumptions, and completion status.

Before accepting any concurrent proof, \sys acquires the same locks and checks that the proof still matches the current specifications.
A proof invalidated by a specification change must pass \code{Check} again using the current specifications.
These checks also apply to top-level functions and functions selected to break cycles, since they may call functions being verified by other tasks.
The locks remain held until the checks and record updates finish, so another revision cannot change a specification between checking the proof and accepting it.

\begin{table*}[t]
\centering
\footnotesize
\setlength{\tabcolsep}{3.2pt}
\newcommand{\na}{\textcolor{red}{?}}
\begin{tabular}{@{}lllrr rrr rr rrr@{}}
\toprule
 & & & & & \multicolumn{3}{c}{Original verification} & \multicolumn{2}{c}{\sys} & \multicolumn{3}{c}{Found by \sys} \\
\cmidrule(lr){6-8}\cmidrule(lr){9-10}\cmidrule(l){11-13}
 & System & Type & \shortstack{Functions} & LoC
 & \shortstack{Effort\\(person-yr)} & \shortstack{Spec\\LoC} & \shortstack{Proof\\LoC}
 & \shortstack{Spec\\LoC} & \shortstack{Proof\\LoC}
 & \shortstack{Infeasible\\specs} & \shortstack{System-level\\spec bugs} & \shortstack{Program\\bugs} \\
\midrule
\multirow{6}{*}{Verified}
 & \atmosphere~\cite{chen2025atmosphere} & Microkernel & 203 & 6,048 & 1.5 & 4,584 & 10,795 & 4,174 & 9,617 & 32/70 & 5 & 0 \\
 & \welder~\cite{cai2026welder} & Cluster controller & 240 & 3,180 & 1.5 & 2,585 & 815 & 3,359 & 323 & 1/397 & 0 & 3 \\
 & \lion~\cite{zhou2025lion} & Async runtime & 117 & 3,393 & -- & 2,685 & 15,824 & 3,241 & 11,725 & 11/72 & 0 & 3 \\
 & \cortenmm~\cite{zhang2025cortenmm} & Memory manager & 185 & 1,769 & 0.7 & 1,654 & 9,717 & 1,503 & 5,827 & 6/35 & 4 & 2 \\
 & \power~\cite{leblanc2025power} & Persistent storage & 399 & 5,531 & 1.5 & 5,636 & 10,190 & 5,511 & 10,266 & 5/69 & 1 & 0 \\
 & DHCP server & Network server & 396 & 6,943 & -- & 9,498 & 15,980 & 8,525 & 12,086 & 1/22 & 0 & 0 \\
\midrule
Unverified & \lean kernel~\cite{demoura2021lean4} & Proof assistant kernel & 908 & 6,215 & -- & -- & -- & 18,429 & 67,637 & / & -- & 7 \\
\bottomrule
\end{tabular}
\caption{Benchmark information and statistics. Note that \sys finds 9 bugs in \lean kernel, 7 of which are confirmed. So we write 7 here. The human effort of previously verified systems come from their papers. }
\label{tab:eval-benchmarks}
\end{table*}

\paragraph{Proof integrity.}
\label{subsec:workflow:cheating}
\code{Check} uses deterministic scripts to ensure that an LLM cannot make verification pass by reward hacking.
First, it runs the underlying verifier, such as \verus, on the proposed proof.
Second, it checks that the function's implementation, the specification being proved, and external specifications have not changed.
Third, it rejects newly added axioms or constructs that bypass verification, such as \code{admit}, \code{assume}, or \code{external\_body} in \verus.
If a check fails, \sys rejects the proposed proof and returns feedback to the LLM.

\paragraph{Verification of recursive functions.}
As described before, all callers of an internal function should be verified before verifying the function.
However, recursive functions make this complex, because they construct cycles in the function call graph.
A cycle of unverified functions blocks progress because each function has an unverified caller in the cycle.
If the cycle contains a top-level function, verification can start with its fixed specification.
Otherwise, \sys first verifies callers that are not reachable from the cycle.
It then selects a function in the cycle whose specification has been generated by callers outside the cycle.
Verification proceeds from that function to its callees, and \sys repeats the selection if another cycle still blocks progress.
When verifying a function in a cycle, \sys reuses any specification already assigned to a callee if it has been verified before.
\sys checks all external specifications for feasibility. For internal functions,
it checks feasibility only in recursive cycles, where specifications can depend
on one another (\Cref{sec:feasibility}).

\section{Evaluation}
\label{sec:eval}

\begin{figure*}[t]
\centering
\includegraphics[width=\linewidth]{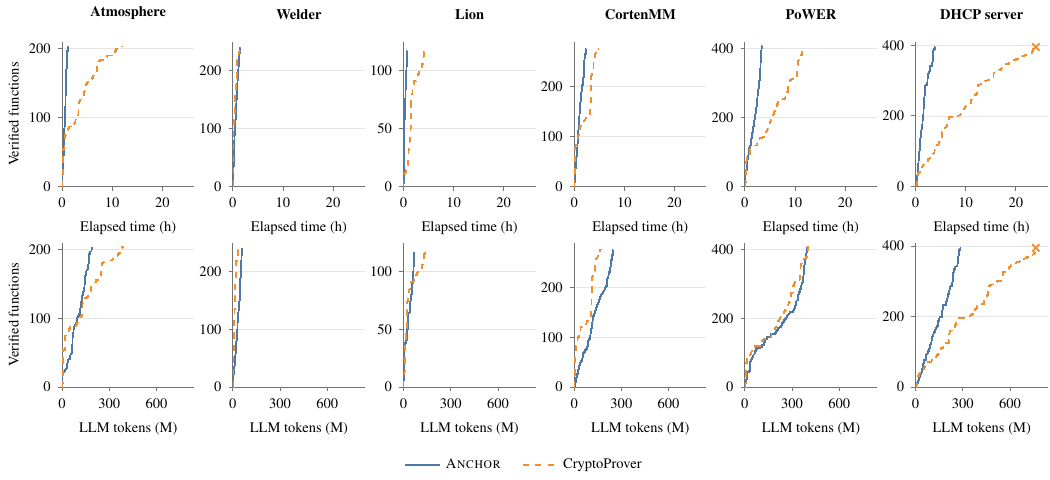}
\caption{Number of verified functions as a function
of elapsed time and LLM tokens.
Note that different components of \cortenmm share some common functions.
Components of \power also share some common functions.
Thus, we count shared functions once per component, giving 276 for \cortenmm (185 distinct) and 408 for \power (399 distinct).
$\times$ marks where CryptoProver times out on \dhcp.}
\label{fig:convergence}
\end{figure*}

Our evaluation considers four research questions:
1) Can the feasibility check find incorrect specifications that invalidate verification results?
2) Can \sys generate internal specifications and proof annotations that verify our
benchmark systems?
3) How much does \sys cost compared with previous work in terms of time and LLM tokens?
4) Can \sys find new bugs in previously unverified real-world complex software?

\paragraph{Implementation.}
\sys supports Rust and C/C++ programs, although its algorithms do not depend on specific programming language.
For Rust programs, \sys writes specifications and proofs in \verus~\cite{verus2024sosp}.
For C/C++ programs, \sys writes specifications and proofs in \verifast.
Given a codebase, \sys constructs an invocation graph.
Then, \sys verifies the functions in top-down order, as described in \Cref{alg:progressive}.
\sys invokes LLMs through the Codex CLI~\cite{openaicodex}.

\paragraph{Benchmarks.} \Cref{tab:eval-benchmarks} presents the benchmarks we work with. The first
six are previously verified Verus programs written in Rust and so within
the scope of both \cryptoprover and \sys. The first five come from the public GitHub repositories of systems published at OSDI or SOSP.
The DHCP server comes from a private GitHub repository and so is absent from the training data of the LLM. Its system-level specification characterizes full functional correctness, including the absence of execution integrity errors such as
memory errors. \Cref{tab:eval-benchmarks}
summarizes the verification of each benchmark, reporting the original verification
statistics and listing the specification issues and program bugs that \sys finds.

\Cref{tab:eval-benchmarks} also reports the specification and proof lines of code (LoC) in the original verified repositories and those in the final versions verified by \sys.
For each of the six systems, we count nonblank, noncomment lines for the verified functions.
Specification LoC includes pre-conditions, post-conditions, and auxiliary specification functions.
Proof LoC includes loop invariants, assertions, proof blocks, and auxiliary lemmas.
We use the Verus parser to count these lines.
The specification and proof sizes are roughly comparable.
\Cref{fig:convergence} plots the relationship between the number of verified functions and token consumption for \sys and \cryptoprover.
\cryptoprover consumes more tokens than \sys for all benchmarks except \welder and \cortenmm.
The figure also plots the number of verified functions as a function
of expended tokens. Note that both systems may verify functions multiple
times, including verifying the same function multiple times against
the same specification. The figure counts only the first final
successful verification of each function.

\subsection{Experimental Setup}
\label{sec:eval-setup}

\paragraph{Baseline.}
To answer the third research question, we compare \sys with \cryptoprover~\cite{sun2026cryptoprover}, an LLM-assisted verifier for cryptographic libraries that targets Rust programs with \verus.
It is developed by an AI for formal verification company called \&Truth.
Note that although \cryptoprover's method is not specific to cryptographic libraries.
Thus, it can be used to verify general program beyond cryptographic libraries.
\cryptoprover uses an agentic loop to iteratively generate
and verify internal specifications.
The agent itself chooses the specification generation and verification
order. In practice we have observed that it follows a relatively unstructured
process in which it chooses a subset
of the functions, generates specifications for the subset,
attempts to verify the specifications, then updates
specifications that do not verify. In practice it often winds up generating
new specifications for previously verified functions in an attempt to make
callers verify with the new specifications. We set the time bound of \cryptoprover to 24 hours.
Note that we modify the public code of \cryptoprover to fix performance bugs and functionality bugs.

\paragraph{Testbed.}
All experiments run on a machine with 16 vCPUs and 64 GB memory.
We use Ubuntu 24.04, \verus 2026.11.29, and \verifast 26.09.
The LLM is gpt-6.2-astra and the Codex CLI is 0.169.0.
\sys can launch at most 8 threads.

\begin{table}[t]
\centering
\footnotesize
\setlength{\tabcolsep}{4pt}
\begin{tabular}{@{}lrrc@{}}
\toprule
System & External functions & Infeasible specs & Original proof \\
\midrule
\atmosphere~\cite{chen2025atmosphere} & 70 & 32 & fails \\
\welder~\cite{cai2026welder} & 397 & 1 & fails \\
\lion~\cite{zhou2025lion} & 72 & 11 & fails \\
\cortenmm~\cite{zhang2025cortenmm} & 35 & 6 & fails \\
\power~\cite{leblanc2025power} & 69 & 5 & fails \\
DHCP server & 22 & 1 & fails \\
\bottomrule
\end{tabular}
\caption{Specifications of external functions that \sys finds infeasible. \emph{Original proof} shows whether the verifier still accepts the system's original proof after the infeasible specifications are fixed to be feasible.}
\label{tab:eval-feasibility}
\end{table}

\begin{table*}[t]
\centering
\footnotesize
\setlength{\tabcolsep}{3pt}
\newcommand{\na}{\textcolor{red}{?}}
\begin{tabular}{@{}lccrrrrrrrrrr@{}}
\toprule
 & \multicolumn{2}{c}{Verifies} & \multicolumn{2}{c}{Elapsed time (h)} & \multicolumn{2}{c}{Tokens (M)} & \multicolumn{2}{c}{Cached (M)} & \multicolumn{2}{c}{Uncached (M)} & \multicolumn{2}{c}{Output (M)} \\
\cmidrule(lr){2-3}\cmidrule(lr){4-5}\cmidrule(lr){6-7}\cmidrule(lr){8-9}\cmidrule(lr){10-11}\cmidrule(l){12-13}
System & CP & \sys & CP & \sys & CP & \sys & CP & \sys & CP & \sys & CP & \sys \\
\midrule
\atmosphere & \textcolor{green!60!black}{\cmark} & \textcolor{green!60!black}{\cmark} & 11.96 & 1.20 & 390.0 & 188.9 & 351.3 & 167.2 & 37.7 & 20.6 & 1.10 & 1.02 \\
\welder & \textcolor{green!60!black}{\cmark} & \textcolor{green!60!black}{\cmark} & 1.81 & 1.48 &40.4 & 60.0 & 36.3 & 51.3 & 4.1 & 8.4 & 0.12 & 0.31 \\
\lion & \textcolor{green!60!black}{\cmark} & \textcolor{green!60!black}{\cmark} & 4.50 & 0.77 &152.6 & 65.8 & 135.4 & 57.8 & 16.8 & 7.5 & 0.48 & 0.52 \\
\cortenmm & \textcolor{green!60!black}{\cmark} & \textcolor{green!60!black}{\cmark} & 4.98 & 2.34 &169.7 & 246.4 & 152.8 & 216.8 & 16.4 & 28.2 & 0.49 & 1.36 \\
\power & \textcolor{green!60!black}{\cmark} & \textcolor{green!60!black}{\cmark} & 11.55 & 3.38 & 400.4 & 398.4 & 362.6 & 352.5 & 36.8 & 43.9 & 1.07 & 1.96 \\
DHCP server & \textcolor{red}{\xmark} & \textcolor{green!60!black}{\cmark} & $>24$ & 3.82 & 764.7 & 285.7 & 688.9 & 249.3 & 73.5 & 34.6 & 2.25 & 1.81 \\
\bottomrule
\end{tabular}
\caption{Elapsed time (in hours) and LLM token use of \cryptoprover (CP) and \sys on the six benchmarks. \emph{Verifies} indicates whether the generated internal specifications and proofs verify the system-level specification.}
\label{tab:eval-cryptoprover}
\end{table*}

\subsection{Infeasible Specification Detection}
\label{sec:eval-feasibility}

For each of the six verified benchmarks, we run the \sys feasibility checker on
all of the external specifications.  \Cref{tab:eval-feasibility} presents the results.
The \emph{External functions} column of \Cref{tab:eval-feasibility} means the executable functions marked \code{external\_body} that are reachable in the call graph from an entry point function.
Specifically, \code{external\_body} is a keyword in \verus.
A Rust function marked with \code{external\_body} will not be verified by \verus, which directly trust the function satisfies the specification.

Every benchmark has at least one infeasible external specification. We next fix each infeasible specification to be feasible, keeping it as close to the original as possible.
For each fixed specification, we also prove that it becomes feasible in \verus.
We then rerun \verus on the systems with the original system-level and internal specifications and proofs.
None of the verifications succeeds.
This demonstrates that the verification of these systems indeed rely on the infeasible specifications.
Note that we only claim the original verification needs to be fixed.
We do not claim that the core contributions of these papers do not hold.

We next analyze the reasons for the verification failures and fix the underlying issues.
The DHCP server verifies after we fix the type invariants in the original proof.
A type invariant is a formula describing some property that always holds for a data structure.
The preconditions of the system-level specifications of \atmosphere and \power
need to be strengthened to establish required relationships between ghost
and concrete state and/or to rule out invalid inputs. With these updates both
applications verify. After fixing three implementation bugs, \lion verifies against the
original system-level specification.
After fixing three implementation bugs, \welder also verifies against the
original system-level specification.
\cortenmm verifies only after applying both implementation and
system-level specification fixes.
To confirm an implementation bug, we construct a counterexample to trigger it such that the input satisfies the pre-condition and the program execution results violate the post-condition.

Based on the evaluation results, the answer to the first research question is that
1) the feasibility check exposes incorrect external specifications in all of our
benchmarks, 2) the incorrect external specifications invalidate the verification, and
3) the incorrect external specifications hide implementation bugs in three of the
six benchmarks.

\begin{table}[t]
\centering
\footnotesize
\setlength{\tabcolsep}{4pt}
\newcommand{\na}{\textcolor{red}{?}}
\begin{tabular}{@{}lrrrr@{}}
\toprule
System & \shortstack{Functions} & Backtracks & Reverifications & Max.\ depth \\
\midrule
\atmosphere & 203 & 1 & 1 & 1 \\
\welder & 240 & 1 & 1 & 1 \\
\lion & 117 & 4 & 5 & 1 \\
\cortenmm & 185 & 5 & 13 & 3 \\
\power & 399 & 3 & 3 & 1 \\
DHCP server & 396 & 11 & 23 & 3 \\
\bottomrule
\end{tabular}
\caption{
\sys backward specification revisions. The number of functions follows \Cref{tab:eval-benchmarks}. \emph{Backtracks} counts the times a callee whose generated specification does not pass verification
obtains a revised specification.
The concrete algorithm of backward specification revisions is described in \Cref{sec:workflow}.
\emph{Reverifications} counts the distinct previously verified functions that are verified again.
\emph{Max.\ depth} is the largest number of levels of callers that one revision changes.}
\label{tab:eval-repair}
\end{table}

\begin{table}[t]
\centering
\footnotesize
\setlength{\tabcolsep}{4pt}
\begin{tabular}{@{}lrrrr@{}}
\toprule
 & & \multicolumn{2}{c}{Completed verifications} & \\
\cmidrule(lr){3-4}
System & \shortstack{Functions} & \sys & Separate & Ratio \\
\midrule
\atmosphere & 203 & 204 & 361 & $1.77\times$ \\
\welder & 240 & 244 & 299 & $1.23\times$ \\
\lion & 117 & 122 & 179 & $1.47\times$ \\
\cortenmm & 185 & 287 & 430 & $1.50\times$ \\
\power & 399 & 416 & 976 & $2.35\times$ \\
DHCP server & 396 & 455 & 3,211 & $7.06\times$ \\
\bottomrule
\end{tabular}
\caption{Completed function verifications in \sys and the Separate variant.
The number of functions follow \Cref{tab:eval-benchmarks}; verifications count repeated proofs and work across components.
DHCP Separate includes only the first 24 hours of a run, which does not pass verification during that period.
The ratio is Separate divided by \sys.
Thus, if we continue to run DHCP Separate, the ratio will become larger.
}
\label{tab:eval-verification-counts}
\end{table}

\subsection{Verification Cost}
\label{sec:eval-cost}

After fixing the infeasible external specifications and applying the bug fixes
described above, we remove all proofs and internal function specifications. We then
deploy \sys and \cryptoprover to attempt to generate new internal function specifications
and proofs.
Note that we use Codex sandbox to prevent agents in \sys and \cryptoprover from reading ground truth answers from local directories or GitHub repositories.
We use deterministic Python scripts to detect and reject reward-hacking for both \sys and \cryptoprover.

As shown in \Cref{tab:eval-cryptoprover}, \sys successfully verifies all
the benchmarks, with verification times ranging from 0.77 (\lion) to 3.82 (\dhcp) hours.
\cryptoprover verifies all but \dhcp, with verification times ranging from 1.81 (\welder) to 11.96 (\atmosphere) hours. \cryptoprover times out on \dhcp after 24 hours.
Overall, verification times are usually smaller for \sys in comparison with \cryptoprover.
Particularly, for the largest system \atmosphere that both verifiers prove successfully, the verification speed of \sys is about 9.97$\times$ faster than \cryptoprover.
This is due to that the verification workflow of \sys enables concurrent verification of multiple functions.
For token consumption, for the largest system DHCP server, \cryptoprover uses about 2.7$\times$ more tokens than \sys, but still fails to verify the system within 24 hours.

Both \sys and \cryptoprover generate and prove new specifications
for functions that have already been verified against a previously generated specification --- \sys during backward specification revisions and \cryptoprover during its unstructured verification
process. \Cref{tab:eval-repair} presents the number of backward
specification revisions and reverifications for \sys.
We compute the table from the run logs and per-function timelines that \sys records.
These numbers show that backward specification revisions happen, but rarely.

\paragraph{Alternative Design Evaluation.}
We evaluate an alternative \sys design, separate verification of invoked functions as described in \Cref{sec:combination}.
Specifically, if a function has multiple callers verification of each caller generates a different specification for the function, this function will be verified against different specifications separately.
This method does not use our method of combining multiple specifications (\Cref{sec:combination}).
For the more easily verifiable applications, separate verification
produces comparable verification times and token usage.
Note that \lion actually runs faster with separate verification, which
we attribute to increased parallelism from the multiple separate verifications.
For \power and \dhcp, verification times and token consumption substantially increase, which we attribute to larger numbers of separate function verifications
as reported in \Cref{tab:eval-verification-counts}.

\subsection{Lean Kernel Verification}
\label{sec:eval-bugs}

To evaluate whether \sys can find new bugs, we apply it to the kernel of the \lean theorem prover. The kernel consists of 6,215 lines of C++ code, 908 functions.
Lean4Lean project re-implements a Lean kernel in \lean and verifies it using \lean, which is still under progress and has not finished.
The system-level specification was obtained from the Lean4Lean project and translated
into VeriFast.
We define system-level specifications for the 21 kernel entry points that \lean code invokes directly, such as \code{lean\_add\_decl}.
The system-level specification comprises 2,049 lines, which covers \code{requires} and \code{ensures} clauses used to define pre-conditions and post-conditions, as well as the ghost definitions that these clauses use.
It also has external specifications for external functions, most of which belong to the \lean runtime (e.g., reference counting and object allocation).

When a function fails verification, we construct a counterexample that triggers the bug by running \lean on a \lean file rather than directly invoking an internal function.
If the bug is successfully triggered, we report the bug to the \lean developers.
If the developers confirm the bug, we fix the function so that verification can proceed to the function's callees.
Because in the top-down verification workflow of \sys, a function verification will be blocked if its callers cannot pass verification.
If \lean developers do not accept it as an implementation bug, the failure may come from an issue in the system-level specifications, so we fix these specifications and rerun \sys.

The verification surfaced nine bugs/issues that we reported to the
\lean developers.
The \lean developers confirmed that seven of these issues are bugs in the \lean implementation and have already fixed five of these bugs.
We fixed the remaining two. The \lean developers also stated that the remaining two
issues involved adversarial inputs. We updated the system-level specification to
exclude such adversarial inputs. With these changes, the \sys generated internal
specifications and proofs verify the \lean kernel.
We do not claim that this verification proves that the \lean kernel is free of bugs, because the kernel implementation depends on a trusted computing base that includes the compiler,
the invoked external functions (we note, however,
that all of the external function specifications are feasible), the operating system, the system-level specifications, and some axioms.
Our results do, however, demonstrate the ability of \sys to find bugs in complex
real-world software.

\section{Related Work}
\label{sec:related}

\paragraph{LLM-assisted automated verification.}
Recent research has made substantial progress on automated verification via LLMs.
Some research uses LLMs to generate proofs given either a theorem or
an implementation with a specification to verify~\cite{yang2025autoverus,mugnier2025laurel,qin2025hotos,zhang2024selene,zhang2026autoreal,chen2024safe,yang2026exverus,li2026tpls,he2026neurosymbolic,li2026goedelcodeprover,di2026reducing,wang2025prometheus}.
There are also benchmarks for LLM-assisted verification~\cite{ye2026verina,ye2026vero,yang2026verusagebench,sun2027vero}.
Specification inference research attempts to extract specifications
from implementations~\cite{wang2026preguss,lin2026verdict,ma2025specgen}.
Our research differs in that we generate specifications for internal functions
with the goal of verifying system-level specifications of top level functions.
Other LLM-assisted verification research~\cite{xia2026symgpt,wang2024smartinv,cao2026i3dp} differs
in that they target smart contract or protocol verification.
More closely related work includes~\cite{sun2026cryptoprover,wen2024autospec,sun2026veristruct},
all of which attempt to generate specifications for internal functions or
data structure verification. In comparison with this research, we demonstrate
the ability to verify larger systems and the ability to verify systems more
efficiently and with fewer tokens. We also identify and characterize the
impact of infeasible external function specifications.

\paragraph{Detection of specification bugs.}
Previous studies have found that formal specifications of software may have bugs~\cite{fonseca2017empirical,priya2022}.
Previous research has proposed several techniques to check specification correctness~\cite{goldweber2024ironspec,abreu2023,amaral2026mutdafny}.
All of these techniques target system-level specification.
Our research differs in that it uses feasibility checks, which do
not require implementation access, to identify
incorrect specifications of external functions.

\paragraph{Traditional formal verification.}
Previous research has produced multiple verified systems~\cite{fscq,dfscq,atomfs,certikos,Klewin2009sel4,sosp23grove,osdi23vmvcc,tej2021gojournal,perennial,cspec,Tao2021VRM,Li2022realms,xupeng2023spoq,zou2024reffs,chen2025atmosphere,zhang2025automan,sun2024anvil,zhou2024verismo,ironsync,armada,veribetrkv,komodo,ironfleet,Nelson2017hyperkernel,yv6,serval,Nelson2020bpf,klee,Helgi2018nickel,sosp2019vigor,hallahan2025oopsla}.
The proposed theories and verification techniques provide the foundation
for LLM-assisted verification. The \sys LLM automation can eliminate
much of the human verification effort and time required to obtain successful
verifications.

\paragraph{LLM-assisted code review.}
Some research focuses on code review via LLMs~\cite{ding2026fmagent,parikesit2025lisa,cheng2026specula,wang2025sgcr,yang2025knighter,lian2025ciri}.
For example, Specula~\cite{cheng2026specula} uses LLMs to abstract system behavior in TLA$^+$ and uses model checking to find bugs.
KNighter~\cite{yang2025knighter} uses LLMs to synthesize static-analysis checkers from historical bug patches.
Our research differs in that the goal is verification of the implementation, not
a model of the implementation.

\section{Conclusion}
\label{sec:conclusion}

\sys is an LLM-assisted automated verifier, which generates specifications and proof for each function.
Compared with prior works, it can identify incorrect specifications and reduce verification cost significantly.

\bibliographystyle{plain}
\bibliography{paper}

\end{document}